\documentclass[sigconf,nonacm]{acmart}

\usepackage{subcaption}
\usepackage{booktabs}
\usepackage{tabularx}
\renewcommand\footnotetextcopyrightpermission[1]{}
\begin{document}

\title[Leviosa]{Leviosa: Familiar Symbols as an Embodiment-Agnostic Language for Robot Tasking in XR}

\author{Yichen Yu}
\affiliation{%
  \institution{North Carolina State University}
  \city{Raleigh}
  \state{North Carolina}
  \country{USA}}
\email{yyu55@ncsu.edu}

\author{Qiao Jin}
\affiliation{%
  \institution{North Carolina State University}
  \city{Raleigh}
  \state{North Carolina}
  \country{USA}}
\email{qjin4@ncsu.edu}

\begin{abstract}
People already have a compact way to say what should happen to things. On a floor plan they circle items, draw arrows to where things belong, cross out what should go, and put a question mark beside what needs checking. We propose that these familiar symbols can serve as a language for tasking robots that does not depend on the robot's body: a symbol states what should happen and where, and the robot that receives it decides how. We present Leviosa, an extended reality (XR) system on Apple Vision Pro in which an operator draws such symbols with a spatial pen (Logitech Muse) on a world-in-miniature of a 30\,$\times$\,30\,m factory hall. A handful of symbols expresses eleven object tasks, because the scene completes their meaning. The same line carries an object to the floor, onto a box, or to the operator, depending on where it ends. An arrow pushes when drawn along the map, but lifts when the pen moves up through the air. Every mark is checked against the selected robot as it is drawn, and refused with a reason when that robot cannot carry it out. The same symbols drive a simulated humanoid (Unitree G1), a drone with a winch claw, and four fixed industrial arms. We evaluate the system without users. A demonstration shows every mark read and carried out by all three robots. A benchmark of 84,000 synthetic marks shows that the reader recognises all but one of 12,000 clean marks and 98.2\% of marks under 1\,mm of simulated tremor. A census of 1,494 tasks, covering every movable object, six tasks and three robots, shows how differently the robots answer: of 240 tasks on objects a person could carry, 40 can be done by all three robots and 83 by only one. We discuss what a shared vocabulary hides about different robots, and the studies with people that should follow.
\end{abstract}


\begin{teaserfigure}
  \centering
  \begin{subfigure}{0.495\textwidth}
    \includegraphics[width=\linewidth]{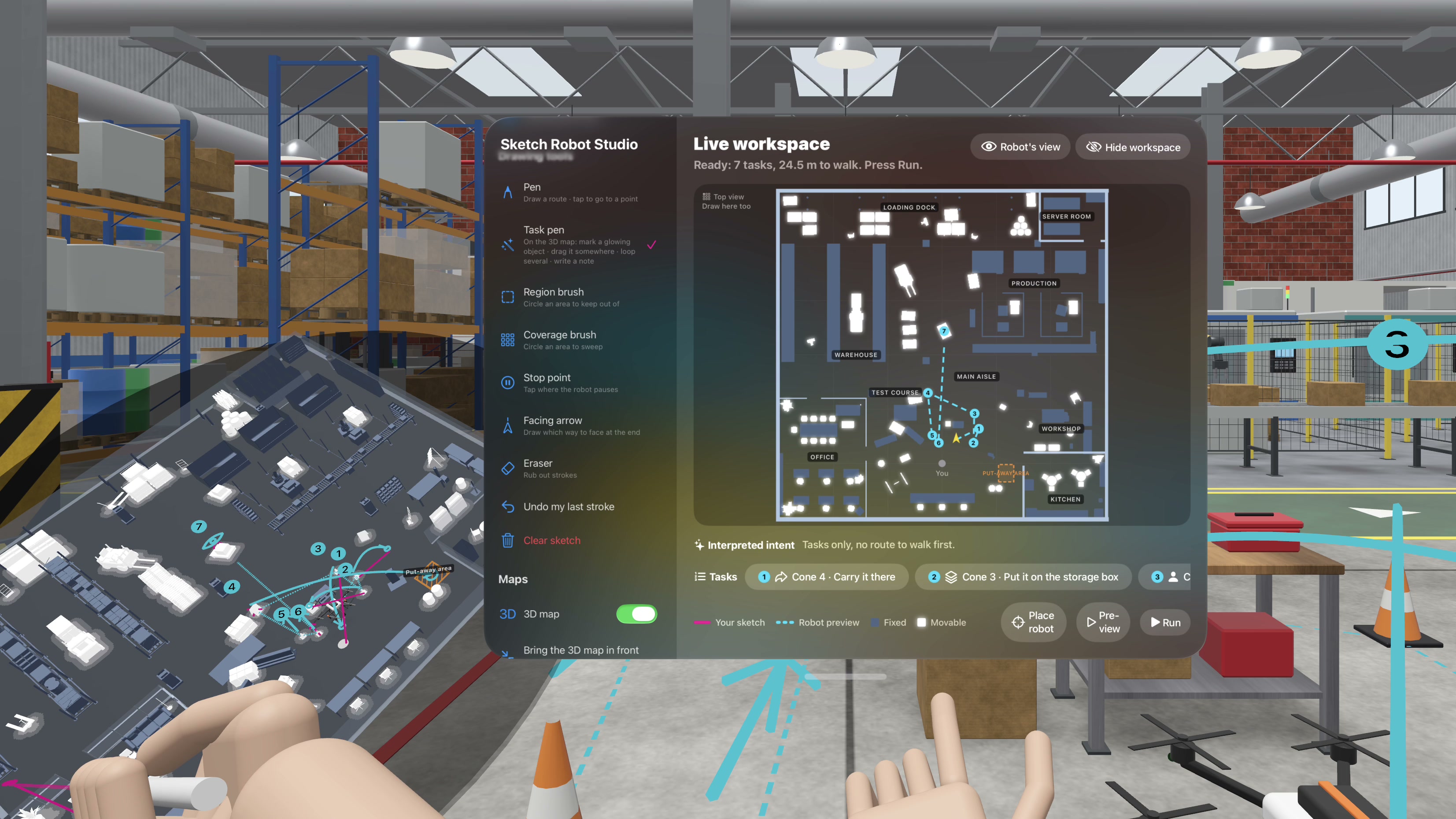}
    \caption{The operator's view: the 3D map (lower left) with drawn marks, and the panel with a top view and the numbered tasks.}
    \label{fig:teaser-op}
  \end{subfigure}\hfill
  \begin{subfigure}{0.495\textwidth}
    \includegraphics[width=\linewidth]{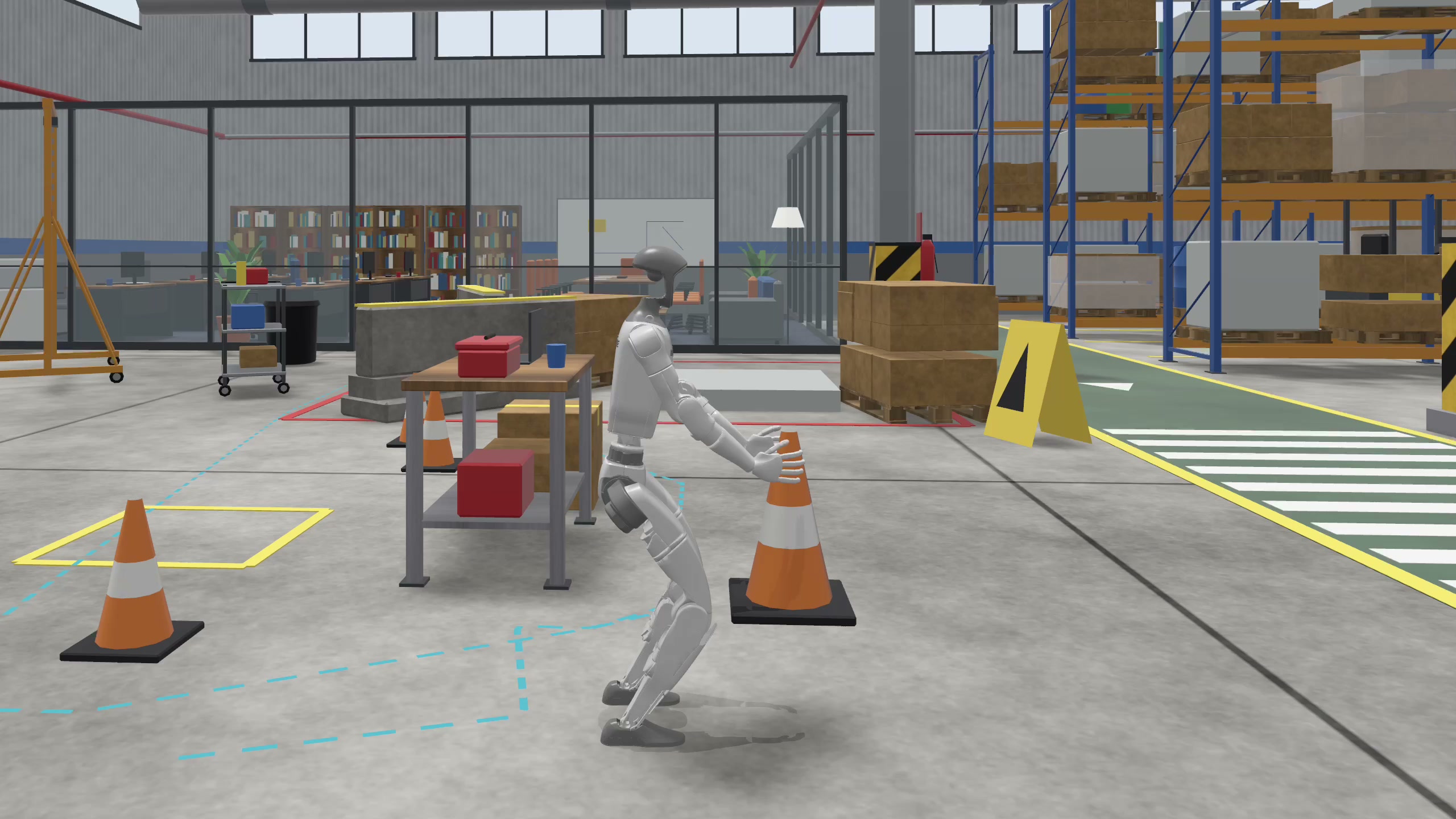}
    \caption{Humanoid (Unitree G1, 1.32\,m): crouches and takes a cone in both hands.}
    \label{fig:teaser-g1}
  \end{subfigure}\\[4pt]
  \begin{subfigure}{0.495\textwidth}
    \includegraphics[width=\linewidth]{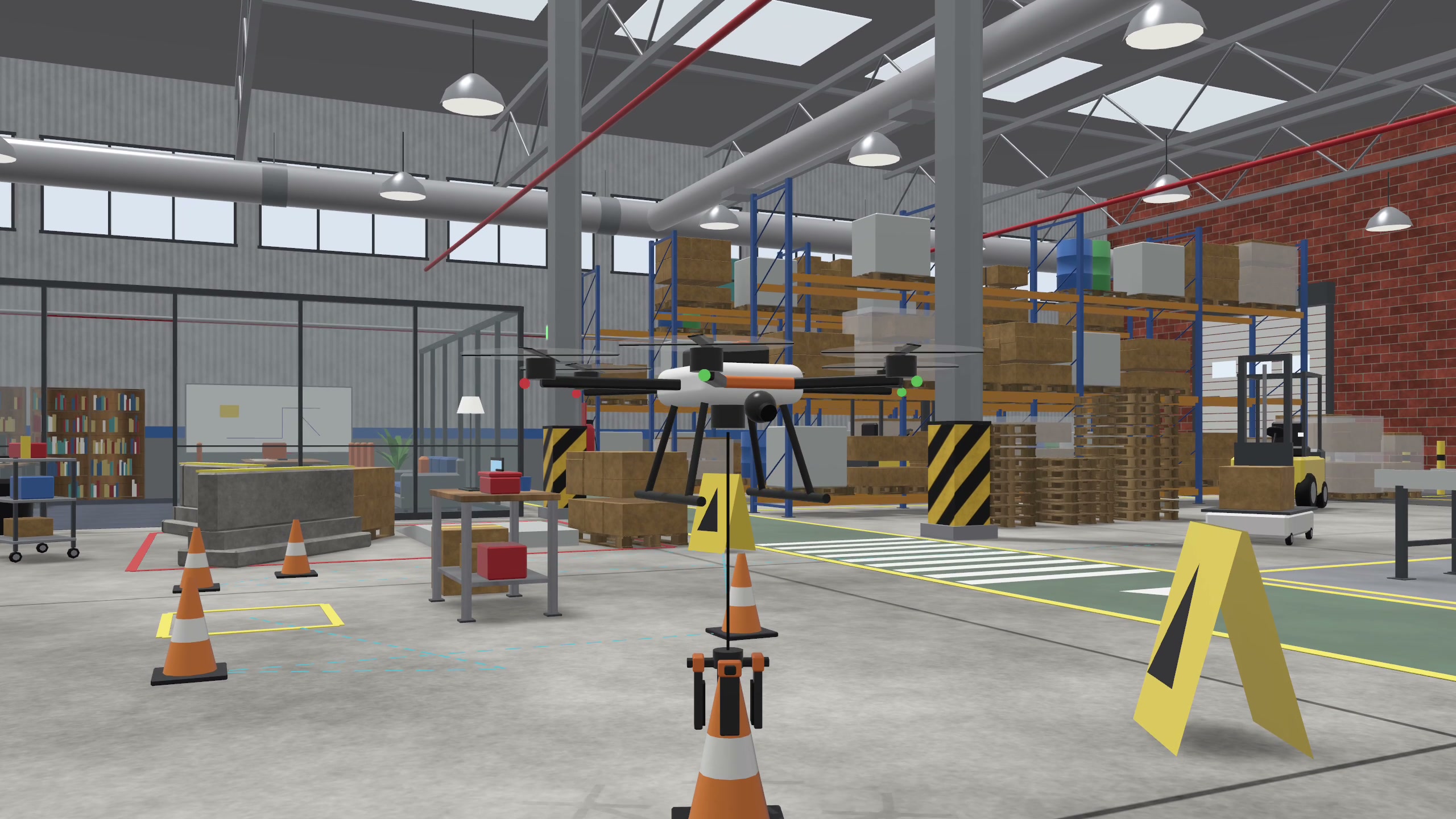}
    \caption{Drone (1\,m hexacopter): carries a cone hanging from its winch claw.}
    \label{fig:teaser-drone}
  \end{subfigure}\hfill
  \begin{subfigure}{0.495\textwidth}
    \includegraphics[width=\linewidth]{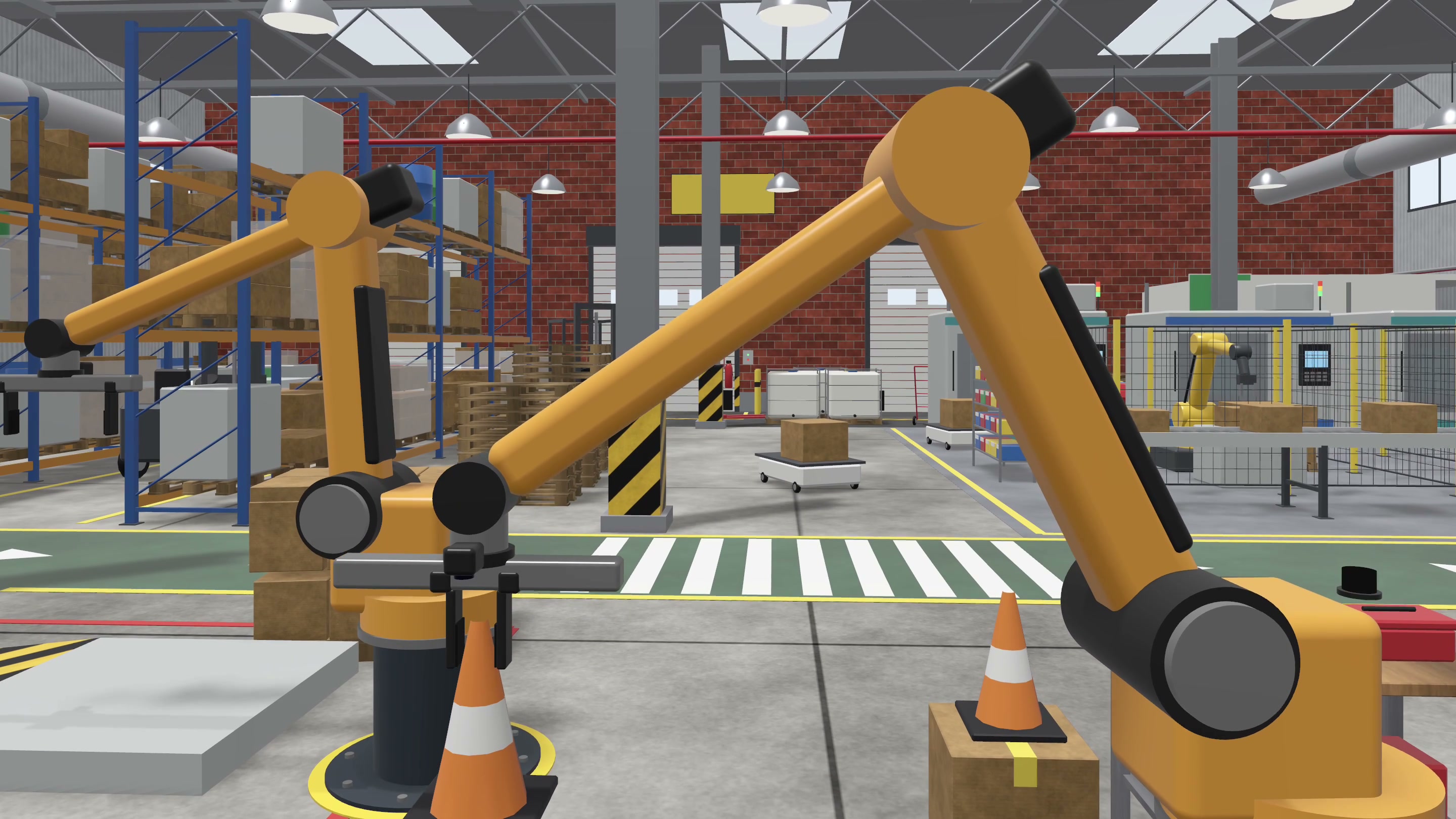}
    \caption{Fixed arms (four, 2.6\,m reach): one takes a cone by its top and passes it on toward the put-away area.}
    \label{fig:teaser-arm}
  \end{subfigure}
  \caption{Leviosa. The operator draws the same familiar symbols on a world-in-miniature with a spatial pen (a), and whichever robot is selected carries them out in its own way (b--d). All frames are from continuous screen recordings of the running application.}
  \Description{Four frames. Top left: a virtual factory hall seen from the operator's position, with a tilted miniature model of the hall at lower left covered in cyan pen marks, a floating panel showing a top-view map, and a hand holding a pen. Top right: a white humanoid robot crouching to grip an orange traffic cone. Bottom left: a six-rotor drone hovering with a cone hanging from a cable under it. Bottom right: a yellow industrial arm on a pedestal holding a cone in its gripper.}
  \label{fig:teaser}
\end{teaserfigure}

\maketitle

\section{Introduction}

Picture a warehouse aisle a few years from now. A humanoid restocks a shelf, a drone checks the top racks, and a pair of fixed arms sorts parcels at the end of the line. A supervisor who wants a fallen cone moved, a sign brought over, or a corner checked faces three robots with three different control interfaces. Each interface asks for that robot's terms: waypoints for the drone, grasp poses for the arm, walking goals for the humanoid. Yet the supervisor's intent is the same each time: \emph{that thing, over there}.

People already have a language for \emph{that thing, over there}. On a printed floor plan, a site manager circles items, draws arrows to where they belong, crosses out what should go, writes a question mark next to something to check, and jots numbers in the margin. These symbols need little explanation; they are part of how people already annotate paper. They are also about the world, not about any particular worker. The same annotated plan could be handed to a forklift driver or to a courier, and each would carry it out in their own way.

This paper proposes that such familiar symbols can serve as a language for tasking robots, and that this language can be \textbf{embodiment-agnostic}. A symbol states what should happen and where; the robot that receives it works out how, within its own body and abilities. The operator states the task, not the motion. Like any language, this one needs three things:
\begin{itemize}
  \item \textbf{A vocabulary.} Ours is a handful of symbols borrowed from paper.
  \item \textbf{A way for context to complete meaning.} Context comes from the scene: a symbol takes its meaning from the objects and places it touches, and from how the hand moved while drawing it.
  \item \textbf{A way to answer back.} The answer comes from the robot: each symbol is checked against the selected robot as it is drawn, and refused with a reason when that robot cannot carry it out.
\end{itemize}

We argue that extended reality (XR) is where this language becomes practical, for three reasons that paper and flat screens lack:
\begin{itemize}
  \item symbols can be drawn in 3D, on a world-in-miniature of the whole site, within arm's reach;
  \item the hand's motion through the air can itself be part of a symbol, so that drawing along the map pushes while raising the pen lifts;
  \item the robot's answer, from a refusal to the finished task, can be shown in place and at full scale, around the operator.
\end{itemize}
Two recent developments make XR ready for it. First, spatial pens for XR headsets have arrived. The Logitech Muse for Apple Vision Pro~\cite{logitechmuse2025} is tracked in six degrees of freedom and has a pressure-sensitive tip, buttons and haptic feedback, so it can draw in the air or on surfaces. Second, robots are diversifying. Humanoids such as the Unitree G1~\cite{unitreeg1} are becoming available alongside drones and arms, and robot learning is moving toward policies that span embodiments~\cite{openx2024}. Interfaces have only begun to follow. Sketch and mixed-reality interfaces exist for mixed teams of ground and aerial robots: one sends a field swarm to move, scan and secure targets~\cite{williamson2023swarm}, and another teleoperates simulated drones and ground vehicles, including having a drone lift and move a box~\cite{villani2023heterogeneous}. Neither lets an operator state object tasks, such as carrying, stacking or turning things, in one vocabulary that each kind of robot carries out in its own way, and object tasks are where robots differ most in how they act and in what they can do.

We present \textbf{Leviosa}, a native visionOS application in which an operator stands in a full-immersion factory hall and draws with the Muse on a world-in-miniature~\cite{stoakley1995wim} of the hall (Figure~\ref{fig:teaser}). Robots differ most in how they get to the thing they act on. Ground robots walk or drive to it, aerial robots fly to it, and fixed manipulators cannot move and must reach it. We therefore implemented one robot from each of these three classes: a humanoid, a drone, and a set of four fixed arms. The same symbols drive all three; the operator switches between them in a panel and draws the same way for each.

This paper makes four contributions:
\begin{enumerate}
  \item \textbf{The idea of familiar symbols as an embodiment-agnostic language for robot tasking}, with four design principles (Section~\ref{sec:principles}):
    \begin{itemize}
      \item symbols state intent;
      \item the scene completes their meaning;
      \item symbols are borrowed from paper;
      \item feasibility is answered while drawing.
    \end{itemize}
  \item \textbf{A vocabulary of familiar symbols} for routes, areas and object tasks. A handful of symbols covers carry, put-on-top, bring-to-me, put-away, group, push, turn, lift, lower, look and parameter notes, because the scene supplies the rest (Section~\ref{sec:vocabulary}).
  \item \textbf{A working XR system} that runs this language on simulated robots from three classes (ground, aerial and fixed), with draw-time feasibility checks, relays between fixed arms, and the robot's camera view pinned back onto the map (Section~\ref{sec:system}).
  \item \textbf{An evaluation without users} (Section~\ref{sec:evaluation}): a demonstration of every mark on all three robots; a benchmark of mark reading on 84,000 synthetic marks drawn with simulated hand tremor; and a census of draw-time feasibility over every movable object in the hall, which shows how differently the three robots answer the same marks.
\end{enumerate}

We have not yet run a user study. We evaluate what can be evaluated without users, following established strategies for systems research~\cite{olsen2007evaluating,ledo2018evaluation}, set out the studies with people that should follow, and say plainly where the work is simulated.

\section{Related Work}

\subsection{Sketching to instruct robots}
Sketching has been used to command robots for over two decades. Skubic et al.\ let an operator draw a sketch map on a Tablet PC, place the robots at their approximate starting positions, and give path and target commands to a team of mobile robots~\cite{skubic2007sketch}. Sakamoto et al.'s Sketch and Run took strokes drawn on a tablet computer showing a top-down view combined from four ceiling cameras, and turned them into commands for a vacuuming robot~\cite{sakamoto2009sketch}. Drawing Board lets operators mark areas and drag goal handles on an augmented live video of a remote robot to specify its actions~\cite{senft2021drawing}. Tabula combined speech with sketches on a 2D map of the environment to author robot programs~\cite{porfirio2023sketching}. Sketch-MoMa uses vision-language models to turn strokes drawn on a camera image into pick, place, move, push and pull tasks for a mobile manipulator~\cite{tanada2025sketchmoma}. MRHaD and MRReP let users draw restricted zones and reference paths directly on the floor for robot navigation~\cite{taki2025mrhad,taki2026mrrep}. In robot learning, RT-Sketch conditions manipulation policies on hand-drawn goal sketches~\cite{sundaresan2024rtsketch}.

Closest to our stance is the work of Williamson et al.~\cite{williamson2023swarm}. Their sketch commands on a map, such as examining an object, following a route and marking a no-go zone, were the primary command interface for a field swarm of up to 80 ground and aerial robots. A HoloLens~2 version issued the same commands by sketching in mid-air or on a virtual map tablet attached to the hand. Robots bid for each command; the command itself often fixed the robot type, and the operator could lasso a subset of robots. That work showed that one sketch vocabulary can direct different kinds of robots. In it, a command's meaning came from the sketch's shape, the tasks were moving, scanning and securing targets, and a failure showed only as a red status once a command was running; one operator asked for checks before starting. We extend the idea in three ways:
\begin{itemize}
  \item to object tasks (carry, put on top, bring, put away, push, turn, lift), where embodiments differ far more;
  \item to marks whose meaning comes from what they touch and from how a 6-DoF pen moves through the air;
  \item to per-robot feasibility shown while the operator draws.
\end{itemize}

\subsection{XR interfaces for robots}
Suzuki et al.\ survey a large body of AR interfaces for robots, including ones that visualise intent and ones that author tasks~\cite{suzuki2022survey}. Pointing and gesture in the physical scene, from laser gestures~\cite{ishii2009laser} to AR touch on actuated objects~\cite{kasahara2013extouch}, lets people refer to things in place. Projected tabletop interfaces such as PATI let users program a robot arm by placing and adjusting projected shapes with touch gestures on the table it works on~\cite{gao2019pati}. AR can also show a robot's planned motion back to people~\cite{walker2018intent}. Several systems let users instruct robots by moving virtual copies of objects:
\begin{itemize}
  \item life-size AR twins~\cite{wang2025ghostobjects};
  \item copies in VR that set assembly goals for a remote arm~\cite{aoyama2024asynchronously};
  \item a dollhouse hologram of a scanned room, where dragging an object makes a Spot robot fetch and place it, with a warning when the drop point is outside the robot's working area~\cite{solergarcia2024holospot}.
\end{itemize}
These share our grounding of goals in objects, but use direct manipulation and target one robot.

For robot teams, mixed-reality systems let operators assign goals in a 3D mini map by dragging robot holograms~\cite{chen2024mr} or by selecting robots and goals on a map~\cite{horus2025}. One mixed-reality interface lets an operator teleoperate drones and ground vehicles together through virtual replicas, tested in a VR simulation of an intralogistics setting~\cite{villani2023heterogeneous}. Actions that combine the capabilities of physically different robots have been offered as selectable labels on the objects themselves~\cite{chaconquesada2020multirobot}.

For drones in particular, three systems let users set goals on a model of the space:
\begin{itemize}
  \item a pen drawing goals and paths on a 3D-printed terrain model~\cite{li2015flyingfrustum};
  \item 3D paths drawn by hand in mixed reality and checked for collisions~\cite{angelopoulos2022dronebrush};
  \item waypoints placed on a floating miniature map~\cite{victor2025iguana}.
\end{itemize}
Our system shares the miniature map and the grounding in objects. It differs in that the operator never handles robots or object copies: they annotate the world with marks, and the selected robot, whatever its body, works out its part.

\subsection{Pens in virtual reality and worlds in miniature}
Worlds in miniature give an overview of a large space and a handle for acting on it~\cite{stoakley1995wim}. Pens have been studied as VR input for sketching on surfaces~\cite{arora2017sketching} and for selection~\cite{pham2019pen}, and pen-and-tablet combinations for 3D sketching~\cite{drey2020vrsketchin}. A tracked pen was more accurate than VR controllers for selection~\cite{pham2019pen}, and resting the pen on a physical surface made VR sketching far more accurate than drawing in mid-air~\cite{arora2017sketching}, which is what a tracked tablet provides~\cite{drey2020vrsketchin}. For robots, a commercial XR pen has been used to point out a mobile robot's goal position and heading in AR. In a study with ten participants it had the shortest mean time to select a goal of four input methods, though the difference was not significant and it received the lowest usability score~\cite{torck2026xrpen}. There the pen selects a goal; in our system its strokes and motion carry the task itself. On visionOS, the default input of looking and pinching is suited to selecting targets, not to tracing a route or writing a number. A tracked pen fills that gap, and the miniature gives it a surface within arm's reach.

\subsection{Marks, gestures, and the division of labour with speech}
Pen interfaces have long borrowed proofreading marks to add, delete and move things~\cite{goldberg1991stylus,kurtenbach1991issues}. A strike-out marks a word for deletion, and on paper text is moved by circling it and drawing an arrow to where it should go~\cite{goldberg1991stylus}; our cross, and our loop followed by an arrow, follow the same conventions. Marks and direct manipulation can be combined in one stroke~\cite{kurtenbach1991issues}. Gesture recognisers~\cite{rubine1991gestures} and sketch languages~\cite{hammond2005ladder} made such vocabularies buildable, and informal sketching has been argued to suit early, uncommitted design~\cite{landay2001sketching}. Since Put-That-There~\cite{bolt1980put}, multimodal work has shown that on maps people prefer the pen to describing locations in words, and use speech and writing for complementary functions~\cite{oviatt1996maps,oviatt1997integration}. Large language models now let robots take spoken instructions grounded in what they can do~\cite{ahn2022saycan}. Language still leaves \emph{where} hard to say precisely: which of five cones, which route, which corner of the floor. We see the pen as the channel for that part.

\subsection{Feedback while authoring robot tasks}
Showing problems while a robot task is being authored, rather than after it fails, has precedents. CoFrame flags unreachable poses, collisions and pinch points as warnings or errors, with details and suggested fixes, while novices build a cobot program~\cite{schoen2022coframe}. An AR toolkit turns a cobot's workspace red when a target is out of reach~\cite{carriero2023toolkit}. HoloSpot warns when a drop point lies outside the robot's working area~\cite{solergarcia2024holospot}. SayCan grounds language in what a robot can do by scoring candidate skills with value functions~\cite{ahn2022saycan}. Each of these checks one robot. In our system the same mark is checked against whichever embodiment is selected, so feasibility is what tells the operator how the robots differ.

\section{Design Principles}
\label{sec:principles}

\paragraph{P1. Symbols state intent; the robot chooses the motion.}
A mark names an object, a place, or a path, and a desired change: \emph{this cone, over there}. It never specifies a grasp, a joint configuration or a flight altitude. This is what lets one vocabulary serve robots with different bodies. It also means the operator does not need to know how a body works in order to give it a task.

\paragraph{P2. Meaning comes from what a mark touches and how the pen moves.}
A few shapes can express many tasks if the scene fills in the rest. A line that starts on an object is a carry. Where it ends decides the rest: empty floor means set it down there, the top of a box or table means put it on top, and the operator's own marker means bring it to me. Because the pen is tracked in 3D, its motion through the air carries meaning that a flat sketch cannot. An arrow drawn along the map surface is a push; the same gesture made by lifting the pen upward in front of an object is a lift.

\paragraph{P3. Borrow symbols people already use on paper.}
Circling, crossing out, drawing an arrow, adding a question mark and writing a number in the margin are conventions of paper maps, plans and proofs. We reuse them with their paper meanings wherever possible. A cross removes the object to the put-away area. A question mark asks the robot to go and look. A number written beside an object and linked to it with a line sets an amount.

\paragraph{P4. Show what the selected robot can do while the operator draws.}
A shared vocabulary risks hiding real differences between robots. To keep it honest, every mark is checked against the selected robot as soon as it is read, using the same checks the robot will apply when it gets there. A task the robot cannot do turns orange, and the status line says why. Reach limits are drawn on the map. The operator learns a robot's abilities from feedback on their own drawing instead of from a manual.

\section{The Symbol Vocabulary}
\label{sec:vocabulary}

We use \emph{symbol} for a kind of sign, such as a cross, and \emph{mark} for one symbol drawn on a particular object or place. Table~\ref{tab:vocabulary} lists the symbols and what each of the three robots does with a mark of each kind. Marks fall into two groups.

\emph{Floor marks} are drawn with the route tools on the floor of the hall, on the 3D map, or on a 2D top view. They are a route to follow, a tap to go to a point, a closed loop to sweep, a closed loop to keep out of, a tap on the route for a stop point, and an arrow for the final facing. These are conventional and we do not dwell on them.

\emph{Object marks} are drawn with the Task pen on the 3D map, on and around the glowing objects that a person could carry. They are the focus of this paper.

\begin{table*}[t]
  \caption{The object marks, and how each robot carries them out. Every mark is checked against the selected robot as it is drawn; the last column gives examples of what each robot refuses.}
  \label{tab:vocabulary}
  \small
  \begin{tabularx}{\textwidth}{@{}p{3.1cm}p{1.9cm}XXX@{}}
    \toprule
    \textbf{Mark (how it is drawn)} & \textbf{Task} & \textbf{Humanoid (G1)} & \textbf{Drone} & \textbf{Fixed arms} \\
    \midrule
    Line from an object to empty floor & Carry there & Picks it up with both hands, walks, sets it down & Takes it by its top with the winch claw, flies with it hanging, lowers it & Nearest arm that reaches takes it by its top; if no single arm reaches, arms pass it on via hand-off spots \\
    \ldots\ ending on a box or table & Put on top & As carry, set on the surface & As carry, lowered onto the surface & As carry, placed on the surface \\
    \ldots\ ending on the operator's marker & Bring to me & Sets it down in front of the operator & Sets it down in front; never flies over a person & Sets it down where the operator can take it; never reaches toward the person \\
    Cross (X) on an object & Put away & Carries it to the put-away area & Flies it to the put-away area & Relayed to the put-away area \\
    Loop around two or more objects & Group & \multicolumn{3}{l}{The next mark applies to every object in the loop} \\
    Arrow drawn along the map & Push 1\,m that way & Pushes it with both hands while walking & Lifts it and sets it down 1\,m that way & Picks it up and places it 1\,m that way \\
    Circle around an object & Turn 90$^\circ$ that way & Walks around it, turning it with both hands & Lifts it a little, turns in the air, sets it back & Turns it with the wrist \\
    Pen moved up (or down) through the air in front of an object & Lift (lower) & Lifts 30\,cm and holds it; lowers it to the floor & Winches it up; lowers it & Raises it; sets it down \\
    Question mark on an object, or over empty floor & Look & Walks over and looks; the picture is pinned on the map & Flies over and looks; picture pinned & Nearest arm aims its wrist camera; picture pinned \\
    Handwriting, linked to an object by a line & Amount & \multicolumn{3}{l}{Numbers become parameters: ``turn 180'', ``50 cm'', ``2 m'' (read on device, English or Chinese)} \\
    \midrule
    \multicolumn{2}{@{}l}{\emph{Refused while drawing, e.g.}} & Too wide to hold between two hands (over about 66\,cm); no room to stand beside it & Too heavy (chairs, tables; payload about 5\,kg) & Too heavy (an AGV); too wide for the gripper (bins); out of every arm's reach \\
    \bottomrule
  \end{tabularx}
\end{table*}

\paragraph{One shape, several tasks.}
The carry family shows P2 most clearly. A single kind of stroke, a line that starts on an object and ends well away from it, yields four tasks depending on what is under its end. If that is the operator's own marker on the map, it means bring to me. If it is the top of another object or a table, it means put on top. Anything else on the floor means carry there. A cross means carry to the one fixed put-away area. The operator never chooses a task type from a menu; they draw where the thing should go.

\begin{figure*}[t]
  \centering
  \setlength{\tabcolsep}{1pt}
  \renewcommand{\arraystretch}{0.6}
  \begin{tabular}{@{}cccc@{}}
    \includegraphics[width=0.247\textwidth]{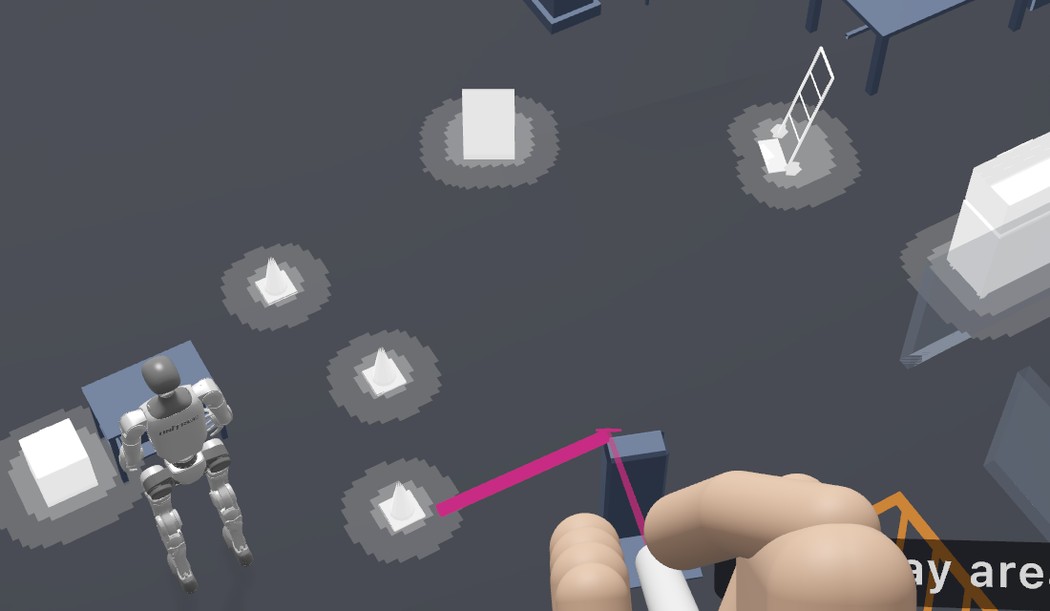} &
    \includegraphics[width=0.247\textwidth]{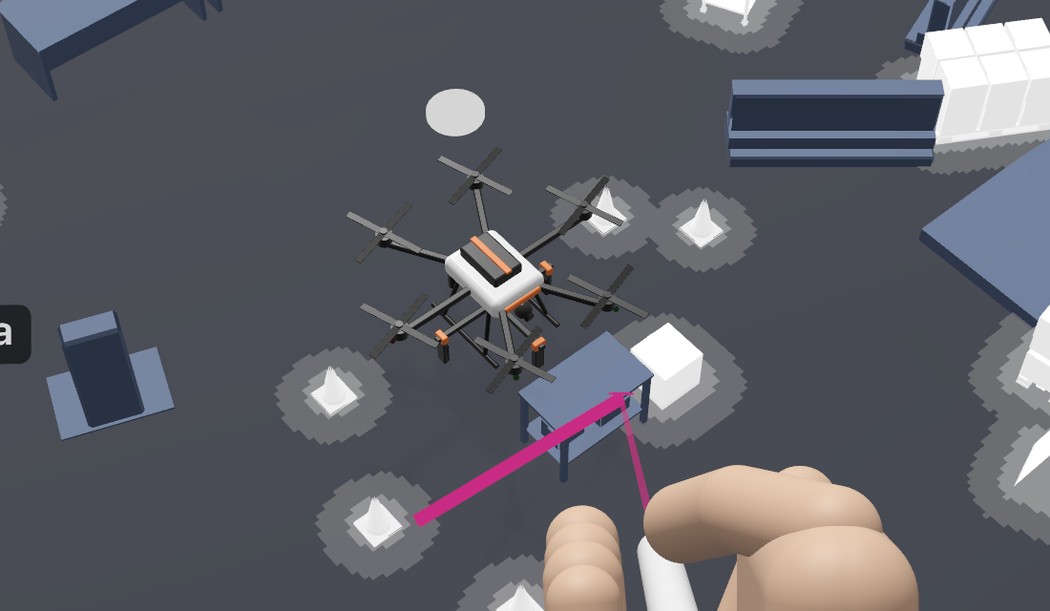} &
    \includegraphics[width=0.247\textwidth]{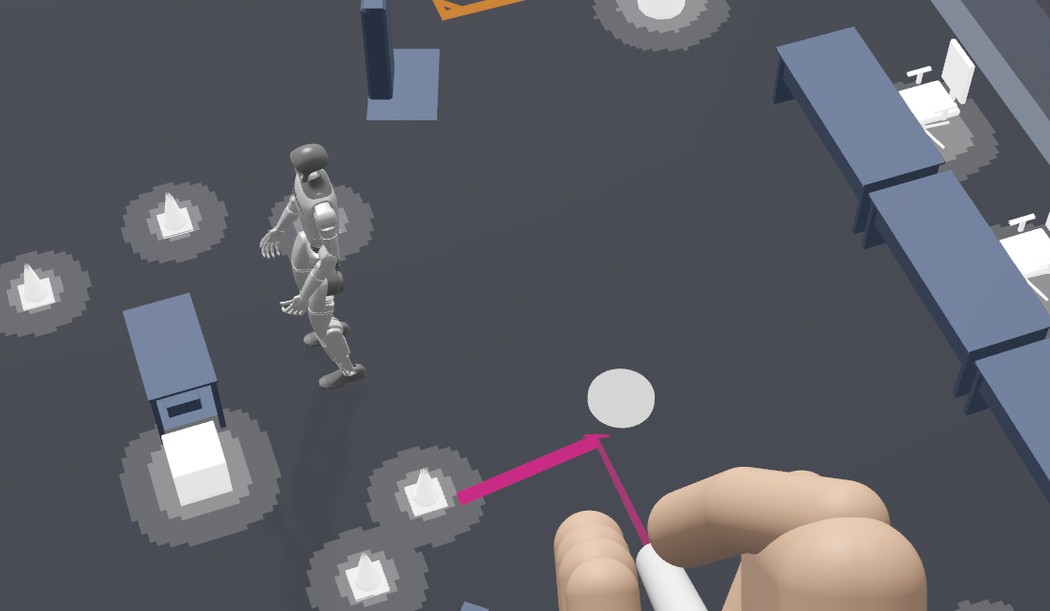} &
    \includegraphics[width=0.247\textwidth]{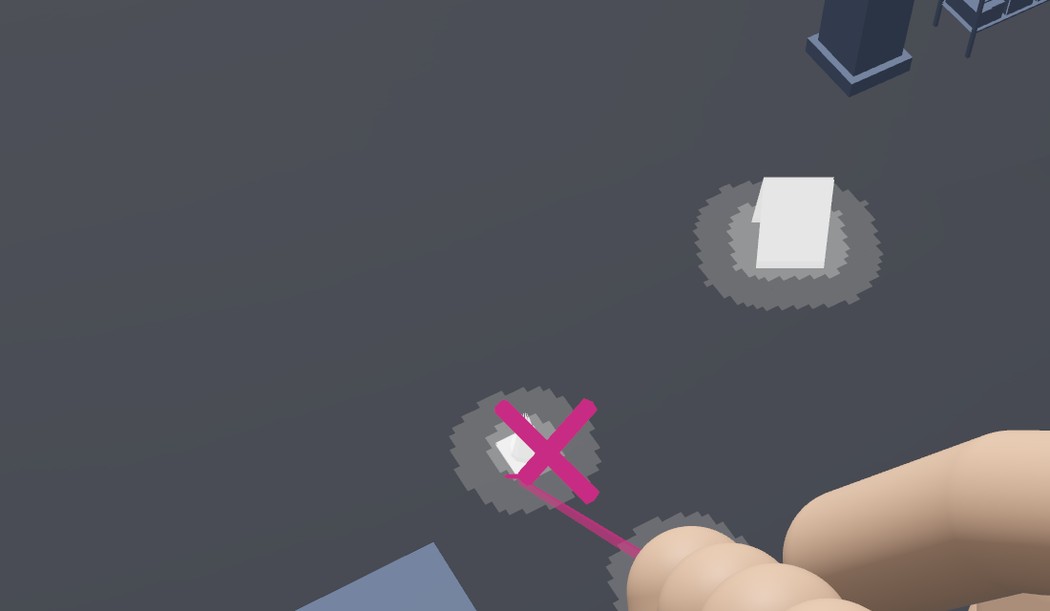} \\
    \includegraphics[width=0.247\textwidth]{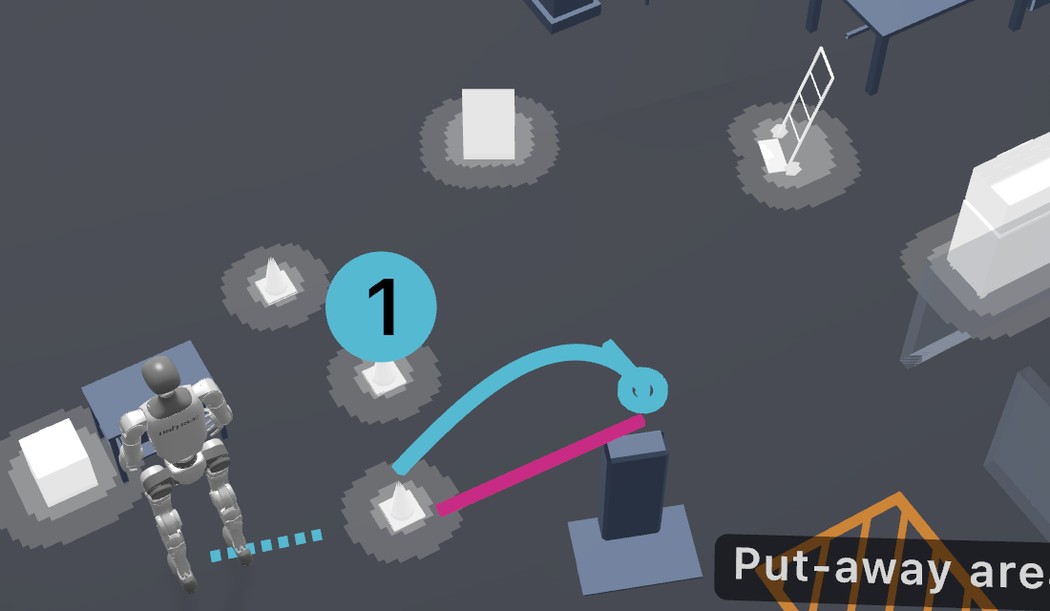} &
    \includegraphics[width=0.247\textwidth]{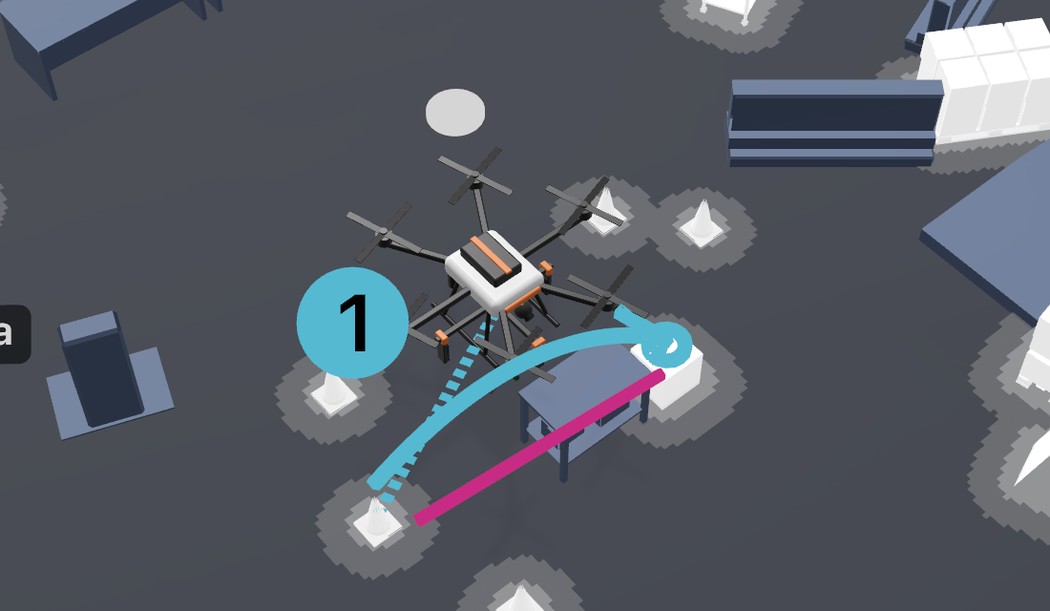} &
    \includegraphics[width=0.247\textwidth]{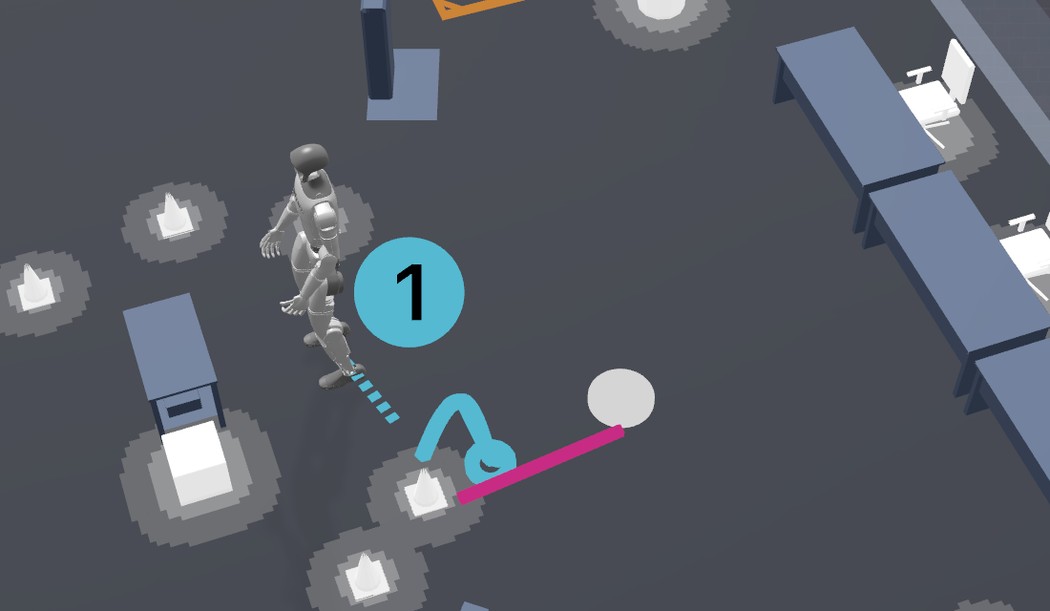} &
    \includegraphics[width=0.247\textwidth]{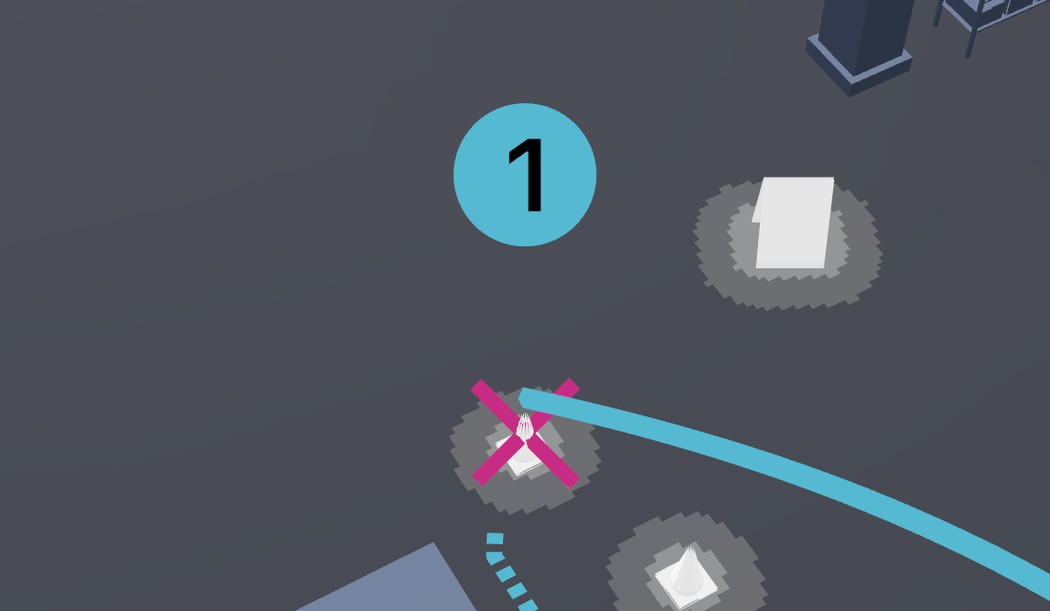} \\[3pt]
    \small (a) Carry it there & \small (b) Put it on top & \small (c) Bring it to me & \small (d) Put it away \\
  \end{tabular}
  \caption{One stroke shape, four tasks. Top row: the operator draws on the 3D map with the pen (magenta ink). Bottom row: a moment later, the mark as read (cyan) and numbered. (a)~A line from a cone to empty floor: carry it there. (b)~The same line ending on a storage box: put it on the box (drone selected). (c)~A line ending on the operator's own marker, the white disc: bring it to me. (d)~A cross on a cone: put it away; the reading arcs to the put-away area. The dotted line is the robot's planned path to the object. Screenshots from the running application; the pen is driven by a script through the same input code as the physical pen.}
  \Description{Eight close-ups of a dark miniature factory floor in two rows. In the top row a large virtual hand holds a white pen whose magenta line runs from a small white cone to a spot on the floor, to a box, to a white disc, and in the last image forms an X on a cone. In the bottom row the hand has moved away; each magenta mark is overlaid by a cyan curved arrow showing where the object will go, and a cyan circle with the number 1 floats above the object.}
  \label{fig:carry}
\end{figure*}

\paragraph{Shape on the map versus motion through the air.}
An arrow is read from above, as it lies on the map, so a push goes in whichever direction the arrow was drawn, through all 360$^\circ$, however the map is turned. Lift and lower are not shapes at all. They are read from the pen's actual movement: at least 4\,cm, mostly vertical, in front of the object. Pointing from afar with the pen's laser therefore always means push; lifting needs the pen brought close and raised. We found that a person lifting a pen translates the whole hand without changing its angle, so the pen's ray sweeps up across whatever stands behind the intended object. The lift is therefore attached to the object aimed at \emph{before} the pull began. The highlight and laser stay on that object throughout, so the operator can see which one will be lifted.

\paragraph{Groups and notes.}
A loop that encloses two or more objects, seen from above, selects all of them, and the next mark applies to the whole group: a loop and then an arrow pushes several cones at once. Writing that starts over empty space goes on an invisible plane just above the miniature. A line from the writing to an object links them, and numbers in the note become parameters. A number without a unit is read as degrees for a turn and metres for a movement, or centimetres if it is over 5.

\begin{figure*}[t]
  \centering
  \setlength{\tabcolsep}{1pt}
  \renewcommand{\arraystretch}{0.6}
  \begin{tabular}{@{}cccc@{}}
    \includegraphics[width=0.247\textwidth]{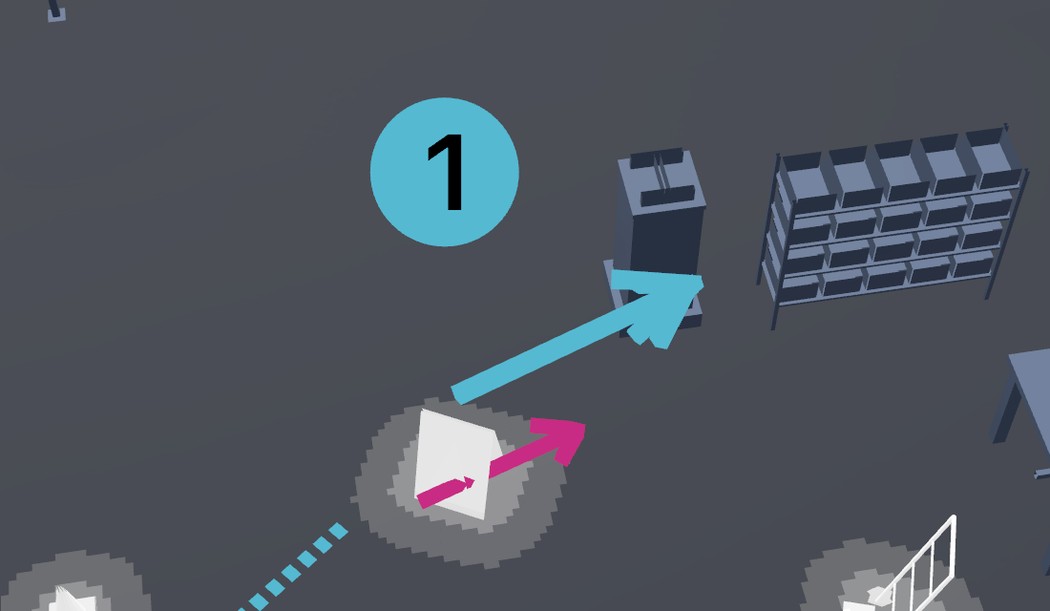} &
    \includegraphics[width=0.247\textwidth]{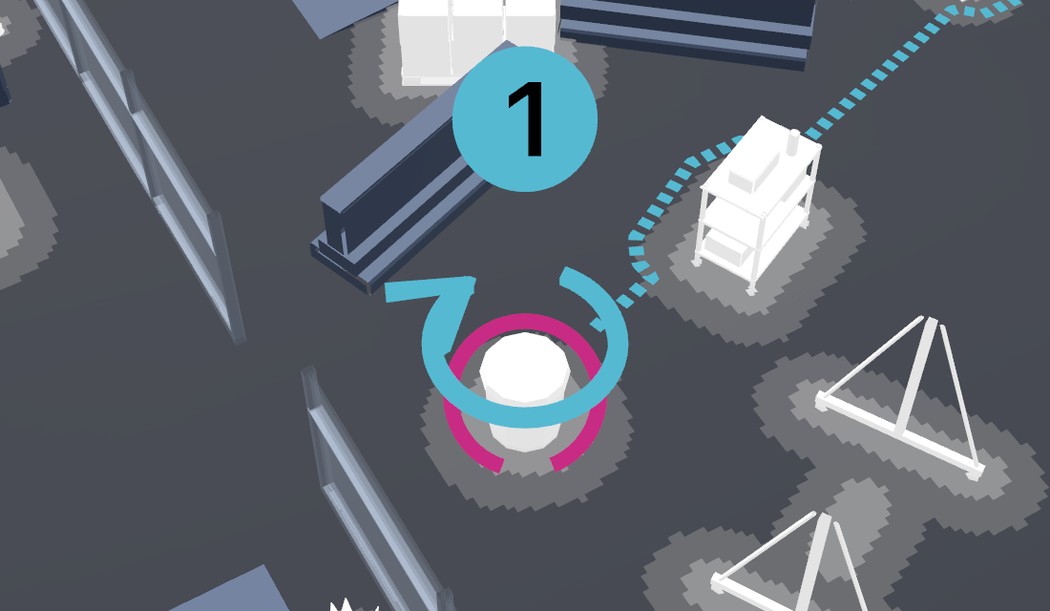} &
    \includegraphics[width=0.247\textwidth]{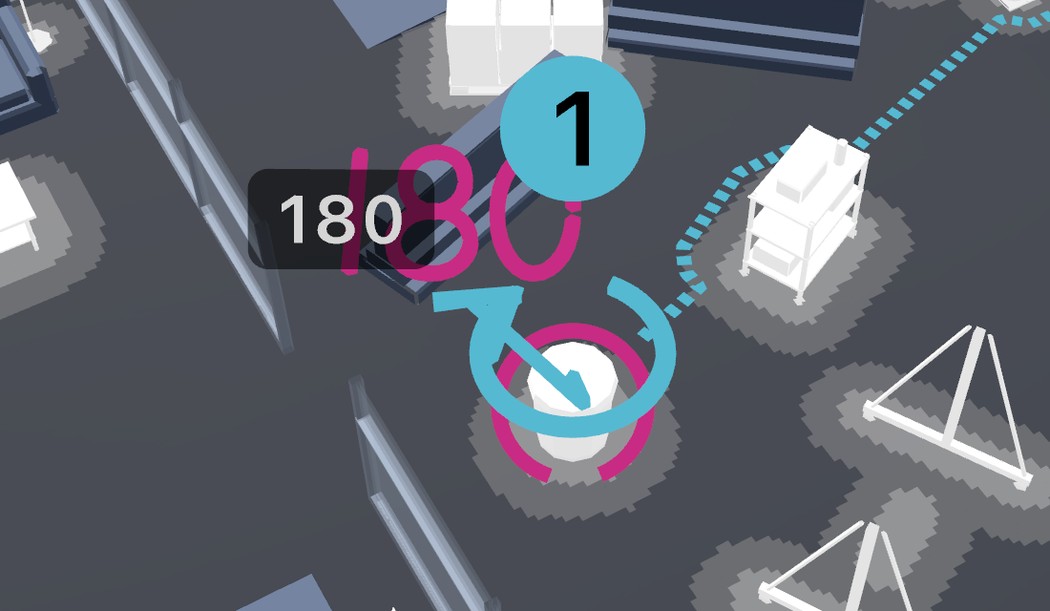} &
    \includegraphics[width=0.247\textwidth]{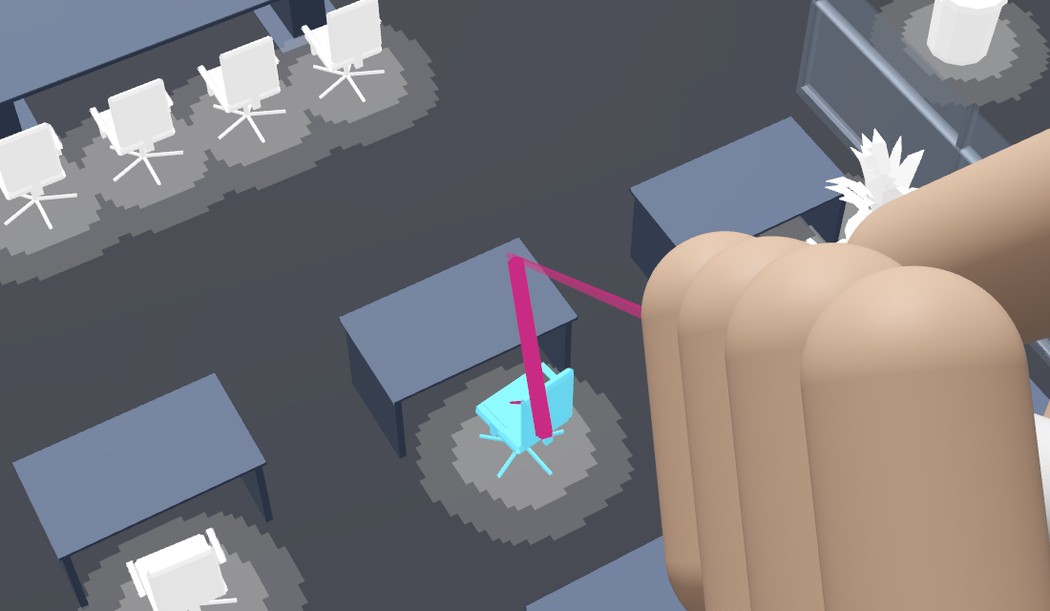} \\
    \small (a) Arrow: push 1\,m & \small (b) Circle: turn 90$^\circ$ & \small (c) ``180'' linked: turn 180$^\circ$ & \small (d) Pen moved up\ldots \\[3pt]
    \includegraphics[width=0.247\textwidth]{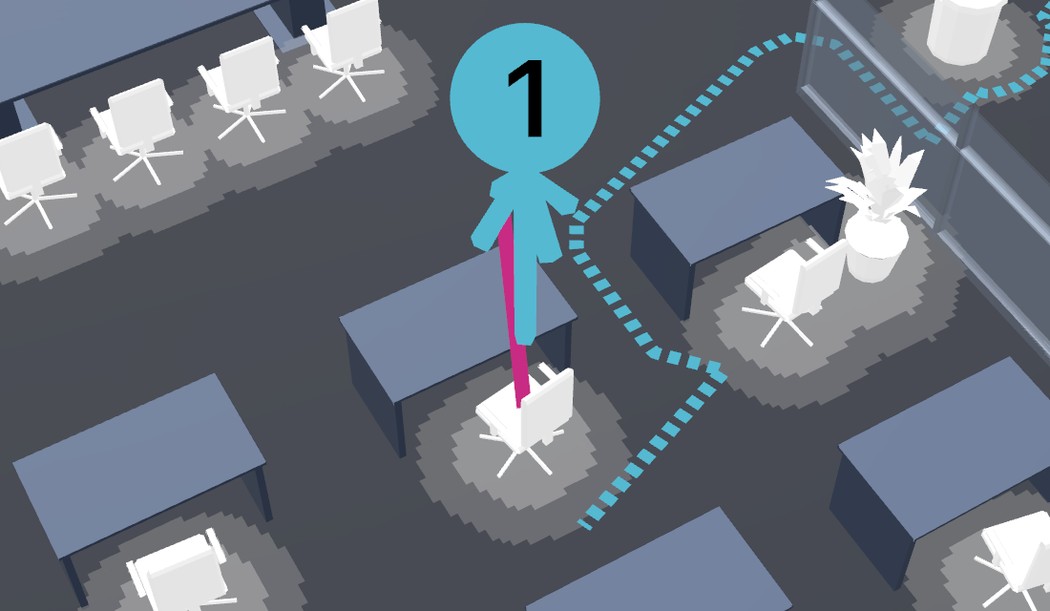} &
    \includegraphics[width=0.247\textwidth]{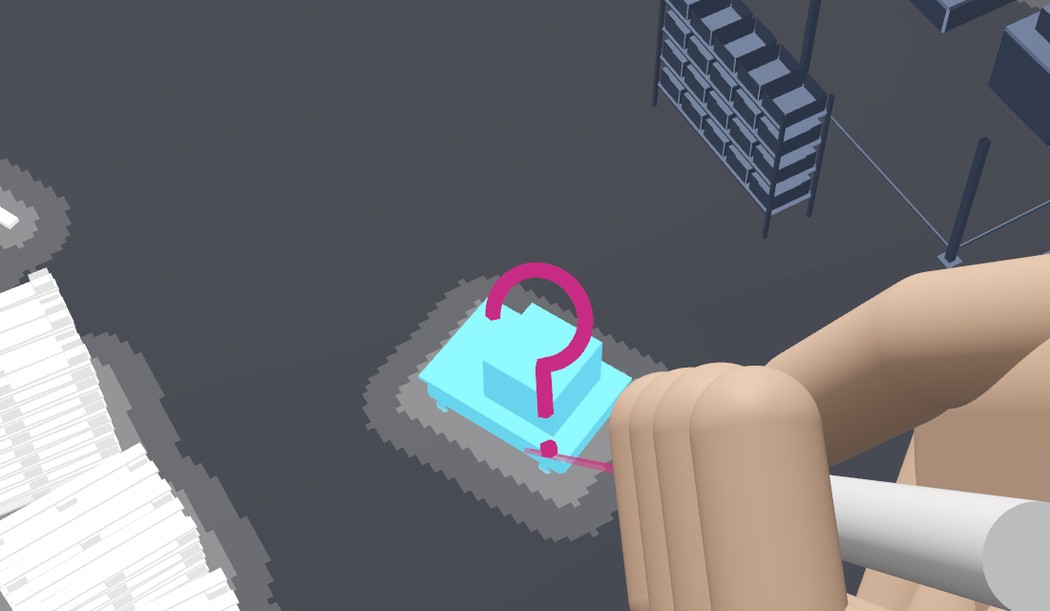} &
    \includegraphics[width=0.247\textwidth]{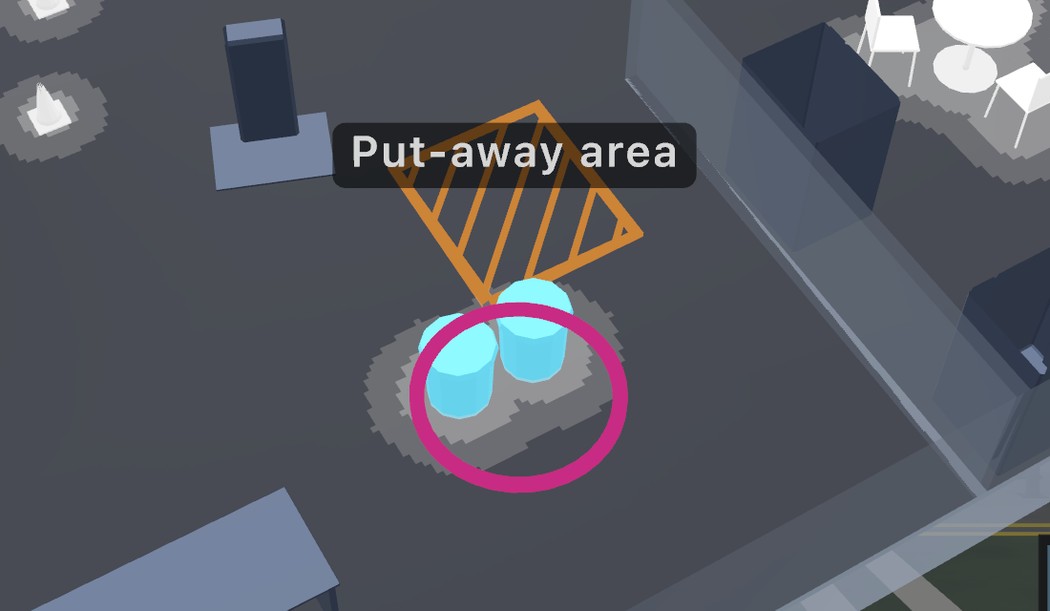} &
    \includegraphics[width=0.247\textwidth]{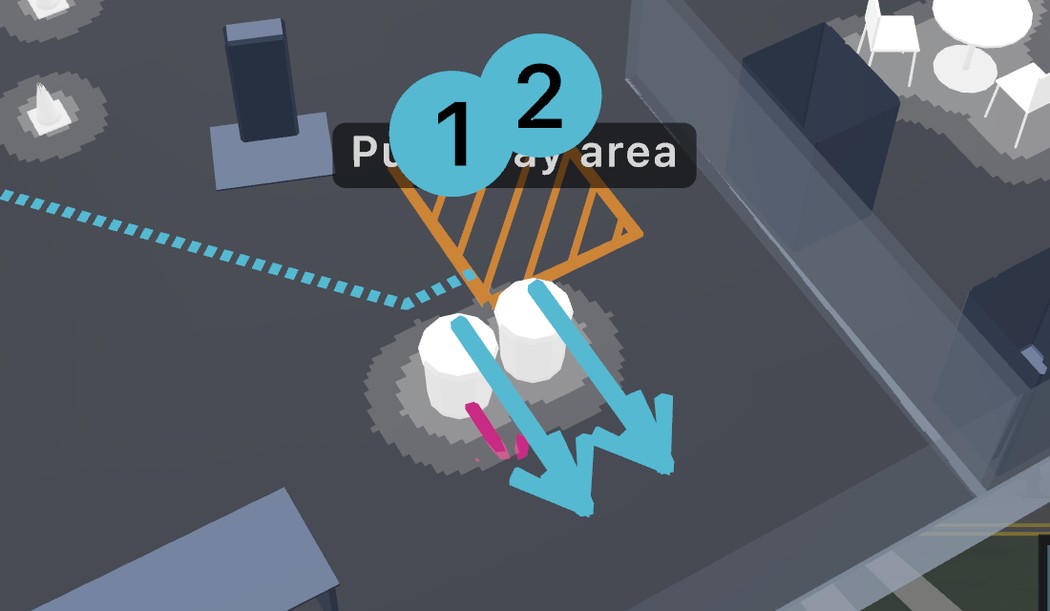} \\
    \small (e) \ldots{} lift 30\,cm & \small (f) Question mark: look & \small (g) Loop: pick out two & \small (h) Then an arrow: push both \\
  \end{tabular}
  \caption{Marks on objects, as drawn (magenta) and as read (cyan). (a)~An arrow drawn along the map pushes the sign 1\,m in its direction. (b)~A clockwise circle turns the bin 90$^\circ$ clockwise. (c)~Writing ``180'' beside it and linking it with a line changes the turn to 180$^\circ$; the recognised number is shown on the note. (d,\,e)~Raising the pen through the air in front of a chair lifts it; this mark is read from the pen's motion, not from its shape. (f)~A question mark on an AGV, being drawn, sends the robot to look at it. (g,\,h)~A loop round two bins picks out both, and an arrow on one then pushes both. All twelve marks in Figures~\ref{fig:carry} and~\ref{fig:marks} come from one run of the figure script.}
  \Description{Eight close-ups of the miniature factory floor in two rows. Each shows a small white object with a magenta pen mark on or around it and, in most, a cyan symbol showing how the mark was read: a straight cyan arrow beside a sign; a cyan turning arrow around a bin; the handwritten number 180 linked to the bin; a vertical magenta stroke rising from a chair with the virtual hand and pen raised; the same chair with a cyan upward arrow; a magenta question mark over a low vehicle with the pen still drawing; a magenta loop around two bins, both lit cyan; and two cyan arrows with the numbers 1 and 2 above the two bins.}
  \label{fig:marks}
\end{figure*}

\paragraph{Sequencing.}
Tasks are numbered in the order they are drawn. The numbers appear above the objects on the 3D map, on the 2D map, and in the full-size hall. A row of task chips in the panel lets the operator reorder, re-edit or delete tasks; sweeping the pen's large button across an object deletes its task. Pressing Run executes the route, if any, and then the tasks in order, replanning after each because earlier tasks may have moved things.

\section{System}
\label{sec:system}

\subsection{Platform and scene}
Leviosa is a native SwiftUI and RealityKit application for Apple Vision Pro. The operator stands in a full-immersion virtual factory hall, 30\,$\times$\,30\,m and 8\,m high. The hall was generated by script in Blender and has 146 objects, 83 of which are movable: cones, signs, boxes, bins, chairs, lamps and the like. Full immersion on visionOS fades out when the head moves more than about 1.5\,m from where it started, so the operator works from one spot. Near things are pointed at directly; everything else is reached through two maps:
\begin{itemize}
  \item A \textbf{3D map}: a 90\,cm turntable model of the hall at about 1:50, cut off at 1.4\,m like a doll's house, placed below and in front of the operator. It can be turned, moved and scaled from 0.5 to 3 times its size.
  \item A \textbf{2D top view} in the panel.
\end{itemize}
Objects a person could carry glow white on both maps and turn cyan when the pen points at them.

\subsection{Pen input}
The Muse is tracked by the headset. Holding its small button draws, either with the tip pressed onto the 3D map or by pointing with a virtual laser from a distance. Its large button erases whatever it sweeps across. A short haptic pulse confirms each accepted stroke. The operator can also draw with a pinch, at the cost of precision. In full immersion the physical pen is invisible, so the application draws a virtual pen at its tracked pose.

\subsection{Reading marks}
Strokes that follow each other within 0.9\,s are grouped into one mark, which is read when the operator pauses; strokes of a note may be up to 1.5\,s apart. What a stroke is gets decided only when it ends, because a circle around a small object starts outside it. The reading proceeds as follows:
\begin{enumerate}
  \item A line from a note to an object, or back, is a link.
  \item A loop around two or more objects is a group.
  \item A line from an object to somewhere well away from it is a carry.
  \item A stroke across or around an object is part of a mark on that object, read as a circle, arrow, cross or question mark.
  \item Anything else is writing.
\end{enumerate}
Circles and arrows are read from above first, then in the plane facing the operator. Arrowheads may be drawn as a separate stroke. Scribbles that are neither are rejected with a message and kept as notes. Notes are recognised on device with Apple's Vision framework, in English and Chinese. Every stroke, reading, refusal and edit is written to a per-session log for later analysis.

\subsection{Checking feasibility while drawing}
\begin{figure}[t]
  \centering
  \begin{subfigure}{\linewidth}
    \includegraphics[width=\linewidth]{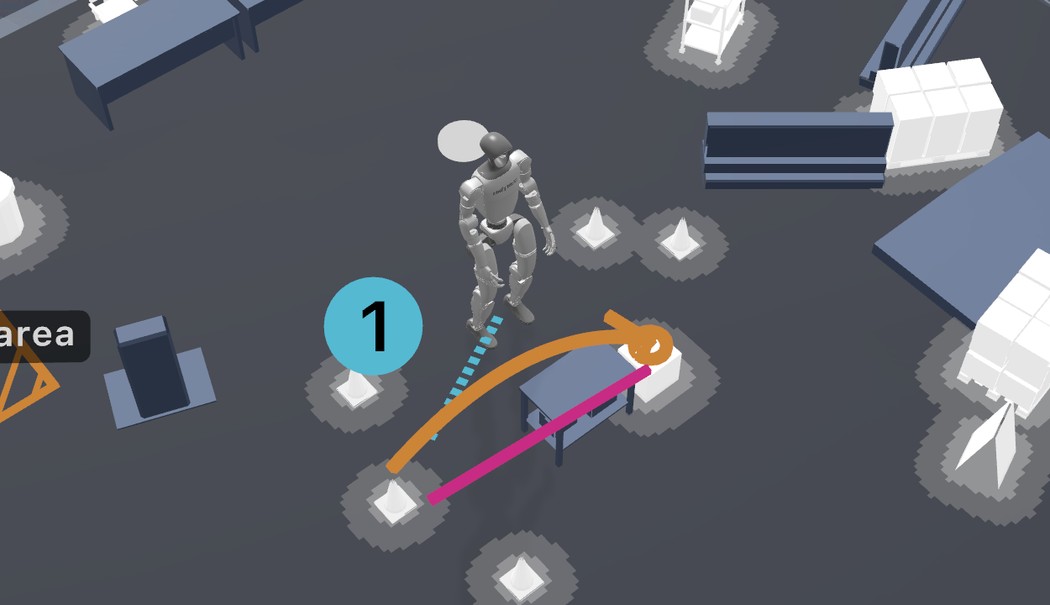}
    \caption{The line of Figure~\ref{fig:carry}b drawn with the humanoid selected. The reading turns orange, and the status line says why: ``It would have to go 53\,cm up; its hands only go 44\,cm.''}
    \label{fig:feasibility-g1}
  \end{subfigure}\\[4pt]
  \begin{subfigure}{\linewidth}
    \includegraphics[width=\linewidth]{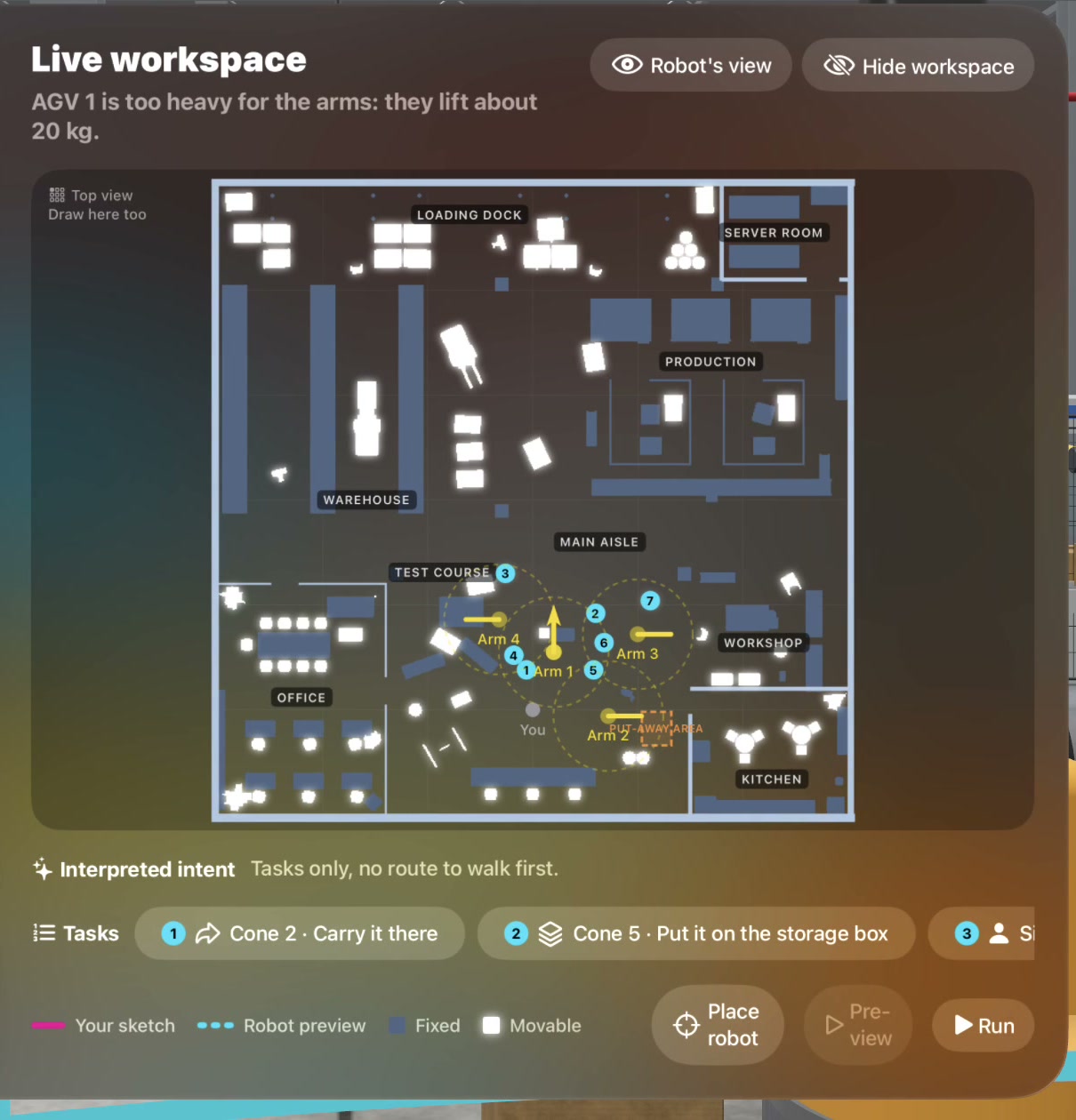}
    \caption{The fixed arms selected. The operator has just pulled up on an AGV, and the status line refuses it: ``AGV 1 is too heavy for the arms: they lift about 20\,kg''. The top view shows each arm's reach as a dashed ring and the seven tasks drawn so far; the chips below list each task.}
    \label{fig:feasibility-arms}
  \end{subfigure}
  \caption{Draw-time feedback: the same marks get different answers from different robots.}
  \Description{Top: a close-up of the miniature floor with a magenta line from a small cone to a storage box, overlaid by an orange curved arrow and a cyan circle numbered 1, and a humanoid robot standing nearby. Bottom: a floating application panel with a list of drawing tools on the left and, on the right, a top-view map of a factory hall with four yellow arm symbols, dashed reach circles, small numbered cyan circles marking tasks, and an orange put-away area. Above the map, a message says AGV 1 is too heavy for the arms. Below the map, task chips read "Cone 2, Carry it there" and "Cone 5, Put it on the storage box".}
  \label{fig:feasibility}
\end{figure}

As soon as a mark is read, the system runs the selected robot's own checks for that task against the current scene. For the humanoid, the checks ask:
\begin{itemize}
  \item whether it can walk to a side of the object;
  \item whether there is room to stand and to reach;
  \item whether the object can be held between two hands;
  \item how high its hands can go;
  \item how far it can turn the object before something is in the way.
\end{itemize}
For the drone they ask whether the object is within its payload and whether there is room to set it down. For the arms they ask:
\begin{itemize}
  \item whether the gripper can take the object across its narrow side;
  \item whether some arm, or chain of arms, reaches both the object and the destination;
  \item whether the destination is clear.
\end{itemize}
A task that cannot be done turns orange and carries a triangle in its chip, with the reason in the status line (Figure~\ref{fig:feasibility}). A task that can only partly be done carries a circle, for example a lift limited by how high the hands go. Checks are repeated when objects move or the robot is replaced.

\subsection{Three classes of robot}
We implemented one robot from each of three broad classes, which differ in how they get to an object. A ground robot walks or drives to it, an aerial robot flies to it, and a fixed manipulator stays where it is and reaches. The robot is chosen in the panel, and tasks drawn afterwards go to it. All three are simulated on the headset at real size.

\paragraph{Humanoid.}
A Unitree G1, 1.32\,m tall. It plans walking routes with A* on a 5\,cm occupancy grid computed from the hall's meshes, keeping a margin from obstacles and from people, whom it waits for by default. For an object task it picks an approach side where its body and outstretched arms fit. It walks there, crouches, and places its hands on the object's real surface, computed from the object's shape: narrow things are gripped at the sides, wide things are held with palms against the near face. It then turns, pushes, lifts or carries the object with its hands kept on it. Carried objects are held at the height where it can walk upright. Motions are kinematic, driven by inverse kinematics, and checked against the meshes for interpenetration. An optional bridge runs the walking in MuJoCo, and can forward it to a physical G1; the physical path has not yet been tested on hardware.

\paragraph{Drone.}
A hexacopter one metre across, with a winch and a four-finger claw on its cable, carrying about 5\,kg: cones, boxes, signs, bins and floor lamps, but not chairs or tables. It cruises at 2.4\,m and flies over anything lower than 1.25\,m while carrying a load, around anything taller. It keeps 0.85\,m from walls and tall objects and 1.1\,m from any person, and never flies over one. It takes things by their top. It cannot push, so a push becomes lift, move and set down 1\,m away.

\paragraph{Fixed arms.}
Four six-axis industrial arms on pedestals placed around the operator area. Each has about 2.6\,m reach, a parallel gripper, a wrist camera, and a payload of about 20\,kg. Between them their reach covers the area. A carry that no single arm can complete is relayed: one arm sets the object down at a hand-off spot that it and the next arm both reach, and the next arm takes it on. A traced route is shared among the arms, with the fingertip gliding a hand's breadth above whatever lies under the path. An arm pauses whenever a person comes within 0.85\,m of its gripper, wrist or elbow, and the status line asks them to step back.

\subsection{Seeing what the robot sees}
A window shows the robot's camera view live: the G1's head camera, the drone's camera, or the active arm's wrist camera. A question-mark task sends the robot to look at the object or spot. The resulting picture is pinned onto the 3D map at that location and listed under ``Seen'' in the panel. The operator can thus ask about a part of the hall they cannot see from where they stand and get the answer back on the map.

\section{Evaluation}
\label{sec:evaluation}

Leviosa is a system contribution, and we evaluate it as one. Olsen cautions that usability testing alone can misjudge new interactive systems, and proposes judging them by the claims they support, such as their generality and how much they let people express with how little~\cite{olsen2007evaluating}. Of the evaluation strategies that Ledo et al.\ identify in toolkit research, we use demonstration and technical performance~\cite{ledo2018evaluation} to test three claims:
\begin{description}
  \item[C1, expressiveness.] A handful of symbols, completed by the scene and by the pen's motion, expresses the object tasks of Table~\ref{tab:vocabulary}, and the same marks drive all three classes of robot (Section~\ref{sec:eval-demo}).
  \item[C2, robustness.] The reader recognises the symbols reliably, including when the hand shakes, and leaves alone shapes that are not symbols (Section~\ref{sec:eval-reading}).
  \item[C3, feasibility while drawing.] The draw-time checks tell the robots apart across the whole hall, quickly enough to answer as the operator draws (Section~\ref{sec:eval-census}).
\end{description}
Whether people find the symbols natural, learn them quickly and prefer them to alternatives is a different claim. It needs studies with people, which we plan in Section~\ref{sec:limitations}.

\subsection{Demonstration: one vocabulary, three robots}
\label{sec:eval-demo}

\paragraph{Method.}
The application includes a scripted pen. A script sets the simulated Muse's tip pose, pointing direction and buttons every frame, so its strokes pass through the same input, grouping and reading code as strokes from the physical pen; only the Bluetooth events are bypassed. We used it in two ways. First, a figure script chooses suitable objects in the hall, brings the 3D map up in front of the operator, draws each mark at the speed of a hand, and logs what the system read. Figures~\ref{fig:carry} and~\ref{fig:marks} are screenshots from its last run. Second, the application's self-test draws every mark in Table~\ref{tab:vocabulary} for each of the three robots, runs the resulting tasks, and checks both what each mark was read as and where each object ended up, for example ``in the put-away area, on the floor'' or ``standing on the box's top''. It also draws marks that must be refused, such as a mark on a forklift. In addition, we recorded each robot carrying out its whole repertoire in one continuous take, with no cuts or speed changes, and inspected the recordings frame by frame for objects passing through hands, grippers or each other.

\paragraph{Results.}
In the figure script's last run, all twelve marks were read as intended. In the self-test's latest full run, all 340 checks passed. Five drawn shapes (a line, a circle, an arrow, a cross and a question mark), a loop, one motion of the pen (up or down) and handwritten numbers together express the eleven object tasks of Table~\ref{tab:vocabulary}. No task needs a menu, a mode or a robot-specific parameter. The leverage comes from context: one stroke shape, a line from an object, yields four tasks depending on where it ends (Figure~\ref{fig:carry}), and the same arrow pushes or lifts depending on whether the pen moves along the map or up through the air (Figure~\ref{fig:marks}). Each robot carried out every mark in its own way (Table~\ref{tab:vocabulary}), and not one mark had to change when the drone and the arms were added to a vocabulary first built for the humanoid.

\subsection{Robustness of mark reading}
\label{sec:eval-reading}

Marks drawn in the air are less regular than marks on paper. The hand has nothing to rest on, and the pen's tracking adds noise of its own. We measured how the reader copes with this using synthetic marks, since we do not yet have a corpus of marks drawn by other people.

\paragraph{Method.}
We generated marks of each symbol with variation in proportion, closure, rotation, stroke order and direction:
\begin{itemize}
  \item \emph{circles} of 0.85 to 1.15 turns, either way round, with an aspect ratio of 0.7 to 1 and up to 15\% drift between start and end; 30\% end in an arrowhead;
  \item \emph{arrows} in any direction, with a shaft bowed by up to 6\% and a head 20 to 40\% of its length at 25 to 45$^\circ$, drawn in the same stroke (40\%) or as a separate stroke after (45\%) or before (15\%) the shaft;
  \item \emph{crosses} of two strokes at 60 to 90$^\circ$ to each other, the second 65 to 100\% as long as the first, crossing 35 to 65\% along each, in any order and direction;
  \item \emph{question marks} with a hook sweeping 225 to 290$^\circ$, a tail, and a dot below drawn as a tap or a short flick, leaning by up to 10$^\circ$;
  \item \emph{shapes that are not symbols} and should be left alone: zigzags, check marks, S-curves, scribbles, and the digits 2, 3, 5 and 7, which an operator writes in notes.
\end{itemize}
Each mark was scaled to 2 to 5\,cm across, the size of a mark on the miniature, and drawn at 8 to 25\,cm/s, slower at the ends of each stroke, sampled at 90\,Hz. We then added tremor: Gaussian noise low-pass filtered at about 10\,Hz, at levels from 0 to 3\,mm standard deviation. We do not know how much marks drawn with the Muse shake, through the hand and the tracking together, so we report a range rather than a single level. The benchmark generated 2,000 marks per kind and level, 84,000 in all, with a fixed random seed, and passed them to the same reader the application uses. A circle counted as correct only if it was read the right way round, and an arrow only if it was read within 30$^\circ$ of its direction.

\begin{table}[t]
  \caption{Percentage of synthetic marks read correctly, by tremor level (standard deviation of the added noise). 2,000 marks per kind and level; circles combine both directions. ``Not a symbol'' is correct when the reader returns nothing. Rounded to one decimal place, so 100.0 can hide one error in 2,000.}
  \label{tab:reading}
  \small
  \begin{tabular}{@{}lrrrrrr@{}}
    \toprule
    & \multicolumn{6}{c}{\textbf{Tremor (mm)}} \\
    \cmidrule(l){2-7}
    \textbf{Mark} & 0 & 0.5 & 1 & 1.5 & 2 & 3 \\
    \midrule
    Circle & 100.0 & 100.0 & 99.5 & 97.8 & 95.1 & 82.7 \\
    Arrow & 100.0 & 100.0 & 98.1 & 88.3 & 66.0 & 22.7 \\
    Cross (X) & 100.0 & 100.0 & 97.4 & 77.8 & 40.8 & 5.1 \\
    Question mark & 100.0 & 100.0 & 96.7 & 85.7 & 67.9 & 36.7 \\
    Not a symbol & 100.0 & 99.6 & 98.4 & 97.5 & 97.3 & 97.4 \\
    \midrule
    All & 100.0 & 99.9 & 98.2 & 90.8 & 77.0 & 54.5 \\
    \bottomrule
  \end{tabular}
\end{table}

\paragraph{Results.}
Table~\ref{tab:reading} gives the results. Without tremor, all but one of 12,000 marks were read correctly; the exception was a handwritten 3 read as a circle. With 1\,mm of tremor, 98.2\% were read correctly. Two thirds of the errors at that level were symbols read as nothing; most of the rest were question marks, check marks and handwritten 3s read as circles. Above 1\,mm, accuracy falls, first for crosses and arrows, whose strokes must look straight, and last for circles. When the reader fails it more often returns nothing than a wrong symbol. Leviosa then says that it could not read the mark and keeps the strokes as a note, so such a failure costs the operator a redraw rather than a wrong task.

\paragraph{What the benchmark changed.}
The first run of the benchmark exposed weaknesses in the reader that our hand-made unit tests had not:
\begin{itemize}
  \item with 1\,mm of tremor, only 66.7\% of crosses were read, because jitter added length to each stroke and made it look bent;
  \item even without tremor, 8.3\% of shapes that are not symbols were read as circles, check marks in particular, because a check mark sweeps far enough round its own middle; so were 9.6\% of question marks whose tail was short;
  \item an arrowhead drawn in the same stroke as the shaft was missed in 30\% of arrows at 1\,mm, once tremor rounded off its corner.
\end{itemize}
We changed the reader in response. It now smooths every stroke over a small fraction of the mark's size before measuring it. It requires a circle to turn as far as it sweeps round its middle, measuring that turning over a coarse copy of the stroke so that small kinks do not count, and it does the same for a question mark's hook. It judges whether a cross's strokes are straight by their distance from the line between their ends rather than by their length, and it looks for the corner of a joined arrowhead a little before the farthest point of the stroke. Overall accuracy rose from 96.6\% to 99.99\% without tremor and from 87.0\% to 98.2\% at 1\,mm. Because the benchmark was used to tune the reader, its numbers are optimistic for variations it does not model; strokes drawn by people on the device are needed to confirm them.

\subsection{Draw-time feasibility census}
\label{sec:eval-census}

\paragraph{Method.}
For each of the three robots, we gave every one of the 83 objects that the scene labels movable six tasks in turn: put it away, bring it to me, push it 1\,m toward the operator, turn it 90$^\circ$, lift it 30\,cm, and look at it. For each task we recorded what the system answered: accepted, accepted in part, accepted but flagged as to be skipped, or refused as the mark was read. The census bypasses stroke reading, which Section~\ref{sec:eval-reading} evaluates. It enters each task where a read mark would, so the same read-time refusals and draw-time checks run as for a drawn mark. That came to 1,494 tasks in all. We also timed how long adding each task and checking it took, in the visionOS simulator on a Mac with an Apple M2 Max.

\begin{table}[t]
  \caption{Draw-time feasibility census: of the 48 objects a person could carry by hand, how many each robot accepts for each task, in full or in part. The other 35 objects that the scene labels movable, such as pallets, drums and forklifts, were refused by all three robots for every task but look.}
  \label{tab:census}
  \small
  \begin{tabular}{@{}lrrr@{}}
    \toprule
    \textbf{Task (mark)} & \textbf{Humanoid} & \textbf{Drone} & \textbf{Arms} \\
    \midrule
    Put away (X) & 20 & 13 & 8 \\
    Bring to me (line to marker) & 20 & 13 & 8 \\
    Push 1\,m (arrow) & 27 & 13 & 8 \\
    Turn 90$^\circ$ (circle) & 30 & 13 & 8 \\
    Lift 30\,cm (pen up) & 39 & 13 & 8 \\
    Look (?) & 48 & 29 & 11 \\
    \bottomrule
  \end{tabular}
\end{table}

\paragraph{Results.}
Of the 83 objects, 35 are things no one moves by hand. Every robot refused every manipulation of them, as intended, and we leave them out below. Table~\ref{tab:census} shows what each robot accepted for the remaining 48, the objects that glow on the map. Across the 240 manipulation tasks (48 objects, five tasks each), 40 (16.7\%) could be done by all three robots, 19 (7.9\%) by two, 83 (34.6\%) by only one, and 98 (40.8\%) by none. The robots differ in what limits them:
\begin{itemize}
  \item the humanoid can handle chairs and other heavy things, and 77 of the 83 tasks that only one robot could do were the humanoid's; it declined mostly for lack of room to stand beside the object (cafe chairs at their tables, for example), because its hands could not lift the object as high as the task needed, or because the object was too wide to hold;
  \item the drone was limited by its payload to cones, signs, bins, a floor lamp and a storage box, and refused chairs, plants and the like as too heavy;
  \item the arms were limited by reach and grip: they could handle eight objects; 20 of the 48 were out of every arm's reach, and 20 were too heavy or, like the bins, too wide for the gripper.
\end{itemize}
A drawing that one robot carries out in full is thus partly impossible for another, often for reasons the operator could not see on the map (Figure~\ref{fig:feasibility}). Adding a task and checking it took a median of 22\,ms (90th percentile 65\,ms, maximum 361\,ms, $n=673$ accepted tasks). A mark is read only after the operator pauses for 0.9\,s, so the answer arrives well within the time the operator already waits for the reading.

\section{Discussion}
\label{sec:discussion}

\subsection{The symbols transfer; execution and feasibility do not}
Not one mark had to change when we added the drone and the arms. What changed was how each robot carries a mark out, and some of those changes alter the task in ways an operator may care about. The humanoid pushes by contact. The drone and the arms cannot push, so they lift the object and set it down a metre away, carrying it over whatever lies in between instead of sliding it. A carry by the arms may be relayed through one or more hand-off spots, which takes longer and briefly leaves the object where the operator never drew it. The census shows the larger difference: what each robot can do at all. Only one in six of the manipulation tasks on objects a person could carry could be done by all three robots. Without draw-time checks, the same drawing would succeed with one robot and fail with another only when it ran. With them, switching robots immediately re-colours the drawn tasks, and the reach rings on the map show the arms' main limit before anything is drawn.

\subsection{How much should the vocabulary hide?}
Principle P1 deliberately hides each robot's motion. Yet the differences above show that motion sometimes matters: sliding versus lifting, a direct carry versus a relay, a lift limited by how high the hands go. Leviosa currently shows feasibility (refusals and partial tasks) and, for the humanoid, a preview of its walking route. Previewing every robot's execution on the map is one way to show more. Letting the operator constrain the execution with further marks, such as ``slide, don't lift'', is another. When an abstraction over embodiments helps, and when it hides what the operator needs to know, is in our view the central design question for interfaces to mixed fleets. Only studies with operators can answer it.

\subsection{Meaning from contact depends on the point of view}
Reading a mark's meaning from what it touches keeps the vocabulary small. But it ties the reading to geometry the operator does not see directly: where the pen's ray lands. Three cases surfaced while we built and evaluated Leviosa.
\begin{itemize}
  \item A person lifting the pen moves the whole hand without turning it, so the ray sweeps across whatever stands behind the intended object. We therefore attach a pull to the object aimed at before it began (Section~\ref{sec:vocabulary}).
  \item When the figure script brought the miniature close, a circle drawn round an object could begin and end with its ray just past the object, on the floor behind it. It was then read as a line from the object to that floor, that is, as a carry. Leviosa now never reads a closed stroke as a line.
  \item An arrow drawn on a bin with the pen held close began with its ray on a gantry near the bin. The arrow was read as a carry of the gantry, which the system refused.
\end{itemize}
These cases suggest a general rule for contact-based symbols in XR. Judge what the hand did, not only where the ray fell. Show the reading at once, as the cyan symbol does, so that a misreading is seen while it can still be undone.

\subsection{Limitations and future work}
\label{sec:limitations}
The most important limitation is that we have not yet studied Leviosa with people. The evaluation above shows what the language expresses, where the reader breaks, and how the robots differ. It does not show whether people find the symbols natural, learn them quickly, or prefer them to alternatives. We plan two studies:
\begin{itemize}
  \item \emph{An elicitation study}~\cite{wobbrock2009userdefined}. Participants are shown each task's effect in the hall and asked to draw a mark that would cause it. It will tell which of our mappings people produce unprompted (a circle for a 90$^\circ$ turn and a cross for ``put away'' are our choices), and will yield a corpus of real strokes drawn in the air.
  \item \emph{A within-subjects comparison.} Participants task each of the three robots with Leviosa and with a baseline that selects an object on the same miniature and then a task from a menu. It will measure time, errors, corrections and workload, and how well participants anticipate what each robot can do.
\end{itemize}

The robustness benchmark uses synthetic marks and a simple tremor model, and it was used to tune the reader. It does not replace recognition rates for strokes drawn by people on the device, which the elicitation study will provide. Every feature has been exercised by the authors on a physical Apple Vision Pro with a Logitech Muse, but all three robots are simulated. The humanoid's manipulation is kinematic rather than physically simulated, though contacts are checked against the meshes. The scene is a single factory hall, and the vocabulary is tuned to objects a person could carry. Leviosa runs in full-immersion VR. In mixed reality, the miniature would be registered over a real site and its robots, and real execution would add failures that simulation does not; the map would then also have to show where and why a robot failed. Finally, the operator selects one robot at a time. With a mixed fleet, the draw-time checks could run for every robot at once, showing which robots can carry out each mark and assigning it to one. The pen could also be combined with speech, the pen marking places and objects and the voice saying what to do with them, as people already divide such input on maps~\cite{oviatt1996maps,oviatt1997integration}.

\section{Conclusion}
We argued that the symbols people already use to annotate paper can serve as a language for tasking robots, one that states intent and leaves the motion to whichever robot receives it. We presented a vocabulary of such symbols whose meaning is completed by the scene and by the pen's motion. We implemented it in XR on Apple Vision Pro with the Logitech Muse, and ran it on a ground, an aerial and a fixed robot. Our evaluation without users showed that a handful of marks expresses eleven object tasks on all three robots. The reader recognised synthetic marks reliably up to about a millimetre of tremor. The same marks met very different answers from the three robots: only one in six of the manipulation tasks in the census could be done by all three. That difference is why the language must answer back while the operator draws. Studies with people are the next step, to learn whether the symbols are as familiar in the air as they are on paper.

\bibliographystyle{ACM-Reference-Format}
\bibliography{refs}

\end{document}